\documentclass[12pt,a4paper]{iopart}
\pdfoutput=1
\expandafter\let\csname equation*\endcsname\relax
\expandafter\let\csname endequation*\endcsname\relax
\usepackage{amsmath,amssymb,bm,graphicx}
\usepackage{booktabs}
\usepackage{hyperref}
\hypersetup{hidelinks}

\newcommand{\dd}{\mathrm{d}}
\newcommand{\ii}{\mathrm{i}}
\newcommand{\ee}{\mathrm{e}}

\begin{document}

\title[Signalling across a black-hole horizon]{Signalling across a black-hole horizon with entangled pilot waves beyond the Born rule}

\author{M D Towler}

\address{Vallico Academy, Via del Collegio 22, Vallico Sotto,
55021 Fabbriche di Vergemoli (LU), Italy}

\ead{mdt26@cantab.net}

\begin{abstract}
In standard quantum theory on a curved spacetime, no signal can
propagate from inside a black-hole event horizon to the exterior because
local interior operations leave the exterior reduced state unchanged. In de~Broglie-Bohm pilot-wave
mechanics, individual entangled trajectories respond across the horizon
on a preferred foliation, and operational no-signalling holds only as a
statistical cancellation in Born-rule quantum equilibrium. Following a
million entangled trajectory pairs between separated boxes in flat
spacetime and across a Schwarzschild horizon in Painlev\'e-Gullstrand
coordinates, with stereo audio-visualisations,
this paper examines how a smooth interior potential pulse affects an
exterior double-slit interferometer when the infalling Dirac fermion
departs from equilibrium. Every exterior statistic remains invariant in
equilibrium, whereas interior non-equilibrium transmits a macroscopic
fringe shift when non-zero fermion mass couples the inward-moving chiral branches. Alongside a pulse-odd deflection, the exterior pattern acquires a
rectified, sign-even shift of 68 standard errors that survives
equal-probability mixtures of opposite-sign pulses through lateral
displacement of commonly transmitted paths. Because zero-mean interior
fluctuations do not cancel out, continuous subquantum information escape
across a locally smooth horizon becomes the expected norm for
evaporating black holes without a firewall whenever extreme interior
curvature or near-horizon ultraviolet physics breaks Born-rule
equivariance.
\end{abstract}


\maketitle

\section{Introduction}
\label{sec:intro}

Why can no signal be sent out of a classical black hole, or faster than
light between two entangled laboratories? In textbook quantum theory on
a fixed curved spacetime, both prohibitions follow from a single
algebraic fact. Local operators supported in spacelike-separated
regions commute, so a unitary operation performed on an interior
subsystem $A$ leaves the reduced density operator
$\hat{\rho}_B = \mathrm{Tr}_A|\Psi\rangle\langle\Psi|$ of an exterior
subsystem $B$ unchanged. Every statistical expectation value
$\mathrm{Tr}(\hat{\rho}_B \hat{O}_B)$ accessible to an exterior
observer is therefore insensitive to what happens inside the horizon.

In the pilot-wave formulation of quantum mechanics introduced by
de~Broglie in 1927 and completed by Bohm in 1952
\cite{debroglie1928,bohm1952,holland1993}, matter consists of particles
or fields occupying definite configurations at all times, steered by a
guiding wave $\Psi$ on multi-particle configuration space. That shift in
ontology splits the textbook no-signalling theorem into two distinct
pieces. At the level of an individual entangled pair, signal-locality
does not hold at all. Applying a local potential to particle $A$
modifies the joint wave function $\Psi(q_A, q_B, t)$ and can alter the guiding velocity of particle $B$ across arbitrary spatial distances, or
across an event horizon once the dynamics is defined on a
horizon-penetrating foliation of spacetime.

The guiding wave and the ensemble are distinct objects. The wave $\Psi$
fixes the velocity of every configuration, while $P(q_A, q_B, t)$ gives the probability density of configurations across an ensemble
of systems
prepared with that same wave. Both $P$ and $|\Psi|^2$ obey the same
continuity equation along the guided flow, so if they agree at one
instant they agree at every later one, a preservation called
equivariance. Equivariant dynamics on a fixed background therefore
never creates a departure from $|\Psi|^2$ in an ensemble that begins
without one, and a calculation of such departures (quantum
non-equilibrium) on such a background must prescribe $P \neq |\Psi|^2$
at the start, keeping the guiding wave and the equations of motion
unchanged.

Operational no-signalling
emerges only at the statistical level, when an ensemble of initial
configurations happens to be distributed according to the Born measure
$P(q_A, q_B, t) = |\Psi(q_A, q_B, t)|^2$. Under that specific measure,
equivariance of the continuity equation forces $B$'s marginal
position density to equal $\langle q_B|\hat{\rho}_B(t)|q_B\rangle$,
causing the non-local deflections of individual trajectories to cancel
out identically in the marginal average.

As Valentini established in 1991 \cite{valentini1991a,valentini1991b},
nothing in the deterministic guidance equations requires $P = |\Psi|^2$
to hold as a fundamental law of nature. Just as classical kinetic theory
treats the Maxwell-Boltzmann distribution as an equilibrium state
reached by dynamical mixing rather than an axiom of mechanics,
pilot-wave theory admits a wider subquantum statistical mechanics in which smooth initial distributions $P \neq |\Psi|^2$ can relax toward
$|\Psi|^2$ on coarse-grained scales under sufficiently mixing dynamics.
Vortex motion in the wave supplies that mixing by stretching and folding
configuration-space densities into fine filaments
\cite{valentini1991a,valentini2005,towler2012,abraham2014}. Whenever an
entangled subsystem remains out of quantum equilibrium, the
cancellation of trajectory deflections in the observed exterior marginal
can fail, which permits an
instantaneous statistical channel along the theory's preferred
simultaneity slices \cite{valentini1991b,valentini2002a}. Whether a
channel opens depends on the state and the coupling, and for a massless
fermion section~\ref{sec:theory} finds that the interior pulse leaves
the guiding velocity field unchanged even out of equilibrium. In gravitational physics, it has
further been suggested that quantum non-equilibrium generated or
preserved in extreme gravitational regimes could allow information to
escape from evaporating black holes across a locally smooth horizon
\cite{valentini2004,valentini2007,kandhadai2020}, while
non-normalisability of the Wheeler-DeWitt wave functional may prevent an
equilibrium Born measure from existing at Planckian curvatures in the
first place \cite{valentini2021,valentini2023}.

Despite three decades of formal discussion, explicit dynamical
calculations of active non-equilibrium signalling along continuous
pilot-wave trajectories remain remarkably scarce. Valentini gave the formal short-time argument for a change of
Hamiltonian in one of two entangled boxes \cite{valentini1991b}, and
Kandhadai and Valentini expanded the wave after an impulsive kick
$\alpha \hat{x}_C \hat{p}_B \delta(t)$ through $\mathcal{O}(\alpha^2)$
and backtracked along free-oscillator trajectories \cite{kandhadai2020}.
Neither integrates trajectories continuously \emph{through} a smooth
local potential, whether a sustained box quench with its $(t - t_0)^4$
convective onset or a finite-duration interior pulse across causal
horizon light cones, with million-pair Born cancellation and sign-even
rectification. Even in flat spacetime, the literature appears to
contain no continuous-time calculation in which a smooth local potential
switches on inside one region, distant guided trajectories visibly
swerve away from their unperturbed twins, Born cancellation is verified
across a large statistical sample, and those same trajectories transmit
a macroscopic density signal once the initial ensemble departs from
$|\Psi|^2$. Still less has been calculated across a general-relativistic
event horizon whose interior wave equation has strictly inward-pointing
light cones, or for interior perturbations that fluctuate in sign with
zero mean.

This paper answers those questions through two million-pair trajectory
calculations on fixed backgrounds, paired with stereo
audio-visualisations that draw the computed wave fields, light cones,
and ensemble histograms while detuning the exterior musical voices in
proportion to the million-pair shifts. In both experiments the listener
hears steady unison in Born equilibrium give way to beating or harmonic
detuning out of equilibrium.
Section~\ref{sec:flat} isolates the statistical mechanism in two
entangled non-relativistic particles in separate boxes, one of which
receives a Gaussian barrier (Supplementary Audio-Visualisation~1,
\emph{The hidden signal}). It derives the $(t - t_0)^4$ onset of the
trajectory deflection and shows the signal appear once Born equilibrium
is removed. Section~\ref{sec:model} replaces the interior box by a
$1+1$-dimensional radial Dirac particle inside a Schwarzschild black
hole on the ingoing Painlev\'e-Gullstrand foliation, entangled with a
far-exterior double-slit interferometer that reads out its influence
(Supplementary Audio-Visualisation~2, \emph{Can a pilot wave carry a
signal out of a black hole?}). Section~\ref{sec:theory} derives a
closed-form transformation along the two inward-moving chiral
characteristics that absorbs the interior pulse into a rotated Dirac
mass operator, proving a strict no-signalling null at zero fermion mass
even out of equilibrium and developing the nonlinear response and
endpoint-partition theory for both odd and rectified even shifts.
Section~\ref{sec:results} presents the million-pair horizon results and
numerical controls, and section~\ref{sec:discussion} examines how
extreme curvature generates quantum non-equilibrium inside black holes
and why rectified even transport makes firewall-free horizon leakage the
physical norm while remaining hidden in cold astrophysical holes.

\section{The flat-spacetime channel and its fourth-order onset}
\label{sec:flat}

Before introducing relativistic spinors and curved-spacetime horizons,
it is instructive to see and hear how an entangled pilot wave carries a
signal between two isolated boxes in ordinary non-relativistic
mechanics, and why the Born rule conceals it.

Consider two spinless particles $A$ and $B$ of unit mass ($\hbar = m =
1$) confined to separate one-dimensional hard-wall boxes $x_A \in [0,
\pi]$ and $x_B \in [0, \pi]$, with no interaction potential linking the
two regions. In terms of the single-box Dirichlet eigenstates
$\varphi_n(x) = \sqrt{2/\pi}\sin(n x)$ of energy $E_n = n^2/2$, let the
pair be prepared at $t = 0$ in the Schmidt-rank-two entangled state
\begin{equation}
  \Psi(x_A, x_B, 0)
  = \sum_{m,n=1}^{2} c_{mn}\,\varphi_m(x_A)\,\varphi_n(x_B),
  \qquad
  c = \begin{pmatrix} a & b \\ b & \ii a \end{pmatrix},
\label{eq:flat_state}
\end{equation}
with $a = 3/\sqrt{20} \approx 0.671$ and $b = 1/\sqrt{20} \approx 0.224$
so that $2(a^2 + b^2) = 1$ and $\det c = (\ii 9 - 1)/20 \neq 0$. Under
the unperturbed Hamiltonian $H_0 = H_{A0} + H_{B0} = -\frac{1}{2}
\partial_{x_A}^2 - \frac{1}{2}\partial_{x_B}^2$, the state oscillates
with period $T = 2\pi / (E_2 - E_1) = 4\pi/3 \approx 4.19$. The
imaginary entry $c_{22} = \ii a$ prevents $\Psi(x_A, x_B, t)$ from ever
becoming real up to a global phase, ensuring a non-trivial guiding
velocity field
\begin{equation}
  \dot{x}_A = v_A(x_A, x_B, t)
  = \frac{\mathrm{Im}\bigl(\Psi^*\partial_{x_A}\Psi\bigr)}
         {|\Psi|^2},
  \qquad
  \dot{x}_B = v_B(x_A, x_B, t)
  = \frac{\mathrm{Im}\bigl(\Psi^*\partial_{x_B}\Psi\bigr)}
         {|\Psi|^2}
\label{eq:flat_guidance}
\end{equation}
at every instant.

At $t = t_0 = 1.5$, a spatially smooth Gaussian barrier is switched on
suddenly at the centre of $A$'s box, through the step $\Theta(t - t_0)$,
and held fixed thereafter,
\begin{equation}
  V_A(x_A, t) = V_0\,\Theta(t - t_0)\,
  \exp\!\left[-\frac{(x_A - \pi/2)^2}{2\sigma_V^2}\right],
\label{eq:flat_hill}
\end{equation}
with height $V_0 = 10$ and width $\sigma_V = 0.2$, while $B$'s
Hamiltonian $H_{B0}$ remains untouched. Because $H(t) = \bigl[H_{A0} +
V_A(x_A, t)\bigr]\otimes 1 + 1\otimes H_{B0}$ is a sum of local
operators, the time-evolution operator factorises as $U_A(t,0)\otimes
U_B(t,0)$ at all times, and unitarity of $U_A$ leaves $B$'s reduced
density matrix $\hat{\rho}_B(t)$ completely independent of $V_0$.

Individual trajectories in $B$'s box tell a very different story, with a
sharp analytical onset in elapsed time $\tau = t - t_0 \ge 0$. Let
$\Psi(t_0 + \tau)$ and $\Psi_0(t_0 + \tau)$ denote the perturbed and
unperturbed two-particle wave functions evolving from the common state
$\Psi(t_0)$ at the switching instant, and compare $\Psi(t_0 + \tau)$
with the locally phase-rotated wave
$\widetilde{\Psi}(t_0 + \tau) \equiv \ee^{-\ii\tau V_A(x_A)}
\Psi_0(t_0 + \tau)$. Because the prefactor $\ee^{-\ii\tau V_A(x_A)}$
depends on $x_A$ alone, $\widetilde{\Psi}$ generates the same exterior
velocity field $v_{B0}(x_A, x_B, t_0 + \tau)$ at every point $(x_A,
x_B)$ as the unperturbed wave $\Psi_0$. Expanding both propagators
through second order in $\tau$ yields
\begin{align}
  \Psi(t_0 + \tau) - \widetilde{\Psi}(t_0 + \tau)
  &= -\frac{\tau^2}{2}\,[H_{A0}, V_A]\,\Psi(t_0) + \mathcal{O}(\tau^3)
  \nonumber\\
  &= \frac{\tau^2}{2}\,V_A'(x_A)\,\partial_{x_A}\Psi(t_0)
   + \frac{\tau^2}{4}\,V_A''(x_A)\,\Psi(t_0)
   + \mathcal{O}(\tau^3),
\label{eq:flat_commutator}
\end{align}
where $[H_{B0}, V_A] = 0$ and $H_{A0} = -\frac{1}{2}\partial_{x_A}^2$,
the expansion holding locally at interior points away from the box
walls.
At first sight, equation~\eqref{eq:flat_commutator} appears to
induce an $\mathcal{O}(\tau^2)$ perturbation in $v_B$ and hence an
$\mathcal{O}(\tau^3)$ deflection in $x_B$. Along the actual guided
trajectory, however, particle $A$ experiences an immediate Newtonian
acceleration $\delta\ddot{x}_A(t_0^+) = -V_A'(x_A)$ from the barrier,
displacing its coordinate relative to its unperturbed path by
$\delta x_A(\tau) = -\frac{1}{2}\tau^2 V_A'(x_A) + \mathcal{O}(\tau^3)$.
Evaluating $\Psi\bigl(x_A(\tau), x_B(\tau), t_0 + \tau\bigr)$ along the
displaced path introduces the convective Taylor term
$\delta x_A\,\partial_{x_A}\Psi = -\frac{1}{2}\tau^2 V_A'(x_A)
\partial_{x_A}\Psi$, which cancels the first term on the second line of
equation~\eqref{eq:flat_commutator} identically. The surviving
$\mathcal{O}(\tau^2)$ term, $\frac{1}{4}\tau^2 V_A''(x_A)\Psi(t_0)$,
multiplies $\Psi(t_0)$ by a real, $x_B$-independent scalar factor that
rescales $\mathrm{Im}(\Psi^*\partial_{x_B}\Psi)$ and $|\Psi|^2$ equally
and drops out of their quotient~\eqref{eq:flat_guidance}. Both the
$\mathcal{O}(\tau)$ and $\mathcal{O}(\tau^2)$ perturbations to
$\dot{x}_B$ therefore vanish along every trajectory away from the nodes
of $\Psi$, leaving
\begin{equation}
  \delta\dot{x}_B(\tau) = \mathcal{O}(\tau^3),
  \qquad
  x_B(t_0 + \tau) - x_{B0}(t_0 + \tau) = \mathcal{O}(\tau^4),
\label{eq:tau4_onset}
\end{equation}
whereas particle $A$ inside the perturbed box departs at
$\mathcal{O}(\tau^2)$. The quartic coefficient, $C_4$ of
equation~\eqref{eq:c4} in~\ref{app:c4}, vanishes on a lower-dimensional zero set of measure zero and everywhere
for a factorised wave, so generic
trajectories have a quartic leading displacement. The statement is
local, assuming that the switching configuration lies away from the
nodes of $\Psi$ in a region where the fields are smooth, with the time
derivatives at the switch taken from the right.

To follow this cancellation and its breakdown across an ensemble, $N =
10^6$ initial configurations $(x_A(0), x_B(0))$ were sampled from the
Born distribution $|\Psi(x_A, x_B, 0)|^2$ and integrated twice from $t =
0$ to $t = 4.2$ using adaptive eighth-order Dormand-Prince integration,
once under $H_0$ and once with the barrier~\eqref{eq:flat_hill} switched
on at $t_0 = 1.5$. The perturbed one-body propagator was expanded in the
lowest $60$ Dirichlet eigenmodes of box $A$; without the barrier it
reproduces an independent integration of the unperturbed trajectories
to machine precision on test paths, and with the barrier it conserves
the norm and leaves $B$'s marginal unchanged to machine precision at ten
times from $t_0$ to $t = 4.2$. The resulting dynamics is shown in figure~\ref{fig:flat}
and in Supplementary Audio-Visualisation~1 (\emph{The hidden signal}),
which displays both boxes, $1500$ ensemble particles, twelve highlighted
trajectories paired with their hollow unperturbed twins, and the $(x_A,
x_B)$ configuration plane. Its soundtrack sonifies each box's mean position in
stereo ($A$ in the left channel from C3 over a quiet ground tone, $B$ in
the right channel from E4, with a struck note marking $t_0 = 1.5$ and
$B$'s perturbed and unperturbed means assigned to twin oscillators
detuned by $20\text{ Hz}$ per unit of mean separation).

\begin{figure}[t]
\centering\includegraphics[width=\textwidth]{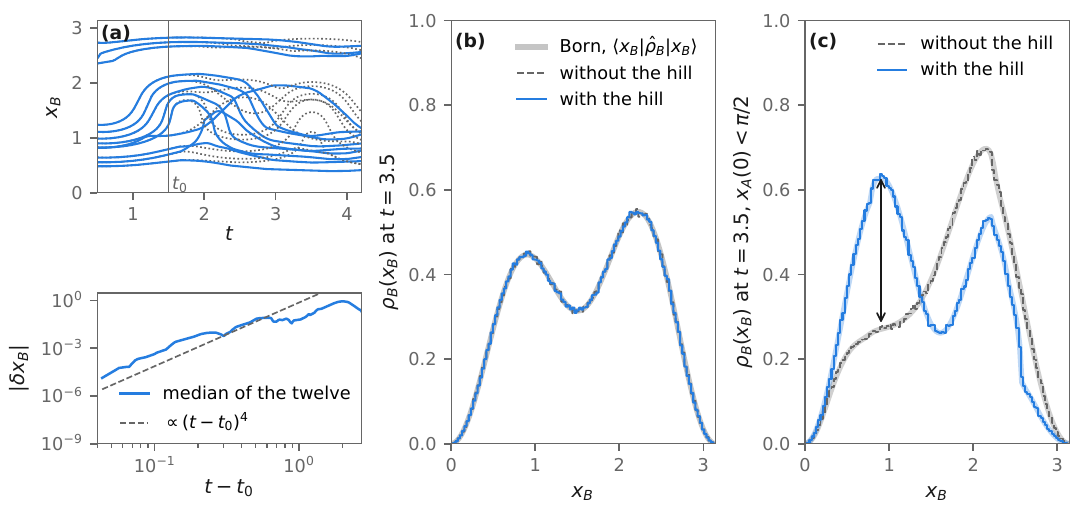}
\caption{\label{fig:flat}Two entangled particles in separate boxes, $10^6$
pairs drawn from $|\Psi(x_A, x_B, 0)|^2$, with the barrier~\eqref{eq:flat_hill}
switched on in box $A$ at $t_0 = 1.5$ (Supplementary
Audio-Visualisation~1). (a) Twelve trajectories of particle $B$ with the
barrier (solid) and their unperturbed twins from the same starting
points (dotted); below, the median separation of the twelve pairs
against $t - t_0$ beside a line of slope four. (b) The marginal density
$\rho_B(x_B)$ at $t = 3.5$ over all $10^6$ pairs, with the barrier and
without, on the Born marginal $\langle x_B|\hat{\rho}_B|x_B\rangle$
(broad grey curve). (c) The same marginal at $t = 3.5$ over the pairs
with $x_A(0) < \pi/2$, normalised to that subset, with the barrier and
without; the broad curves are the corresponding marginals computed
without sampling, and the arrow marks the largest difference. Histograms
of $120$ bins.}
\end{figure}

From the instant the barrier rises in $A$'s box, generic trajectories in $B$'s box peel away from their unperturbed
twins, the twelve highlighted pairs reaching a median individual
displacement of $0.070$ box units by $t = 2.0$ (about $0.042$ over the
full ensemble). The predicted
$\tau^4$ power law is borne out on eight weak-barrier test paths, where
the ratio of the displacement at
$\tau = 0.005$ to the predicted fourth-order term lies within $2.4\%$ of unity for
six of them and is $0.903$ and $1.235$ on the remaining two paths. Halving $\tau$ to
$0.0025$ cuts both residuals in half
($0.953$ and $1.112$), confirming an $\mathcal{O}(\tau^5)$ remainder.
When all $10^6$ pairs drawn from $|\Psi(0)|^2$ are
retained with equal weight, those individual deflections compensate one
another across configuration space so completely that $B$'s marginal
histogram matches the analytic Born marginal at pooled
$\chi^2/\mathrm{dof} = 1.06$ and $1.04$ across five post-switch times,
the two shared-start histograms also agreeing within sampling
fluctuations (unpaired $\chi^2/\mathrm{dof}$ between $0.69$ and $1.00$).
At these five times the barrier shifts the mean position
$\langle x_B \rangle$ by less than $4 \times 10^{-4}$. In the right audio channel of Supplementary
Audio-Visualisation~1, the twin oscillators remain fused in steady
unison, with a beat rate of $0.008\text{ Hz}$.

Suppose now that not a single trajectory is recomputed, and the analysis
selects from the same $10^6$ pairs the out-of-equilibrium sub-ensemble
in which particle $A$ started in the left half of its box, $x_A(0) <
\pi/2$, with initial distribution $P(x_A, x_B, 0) \propto \Theta(\pi/2 -
x_A)|\Psi(x_A, x_B, 0)|^2 \neq |\Psi(x_A, x_B, 0)|^2$ (a Born weight of
$\frac{1}{2} + 0.4/\pi$, or $62.7\%$ of the sample). The selection is a
numerical representation of a postulated non-equilibrium preparation for
the unchanged guiding wave, and not a laboratory quantum post-selection
of an equilibrium source, since measuring or filtering $A$ would also
change the conditional wave; a physical use of the channel needs an
independent source of non-equilibrium. With the right-half compensating
paths absent,
the non-local deflections in box $B$ no longer balance. For $t > t_0$, $B$'s marginal density departs from its unperturbed curve
with the analytical $(t - t_0)^4$ onset of
equation~\eqref{eq:app_marginal}, whose fourth-order coefficient agrees
with small-$\tau$ differences to within $4.7\%$ at $\tau = 0.0125$ for
the weak test barrier $(V_0, \sigma_V) = (1, 0.3)$. The largest vertical
difference between the two marginals computed without sampling,
$\max_{x_B}|\Delta\rho_B(x_B)|$ with the subset normalised to unit area,
is $0.15$ at $t = 2.5$, rising to $0.36$ at $t = 3.5$, against
unperturbed peak densities of $0.785$ and $0.70$, and this difference
exceeds five standard errors of the sampled histogram difference in $65$
of $120$ bins at $t = 2.5$ and in $106$ at $t = 3.5$. In the
soundtrack of Scene~2, the struck note at $t_0 = 1.5$ starts an acoustic
beat in $B$'s right-channel voice that grows from $0\text{ Hz}$ in proportion
to the transmitted signal, reaching $6.2\text{ Hz}$ at $t = 3.65$. Nothing crosses spatially between the two
boxes, and every particle follows the same deterministic path as in the
equilibrium run; operational no-signalling in flat spacetime was a
property of the initial Born distribution alone.

\section{A horizon-penetrating Dirac and double-slit model}
\label{sec:model}

To test whether non-equilibrium guidance can carry a controllable signal
out of a black hole, the sender must sit inside a genuine relativistic
horizon whose causal cones forbid any outward wave propagation, while
remaining entangled with an interference experiment outside. Natural
units $\hbar = c = 1$ and horizon radius $r_h = 2GM = 1$ are used
throughout, so that the surface gravity is $\kappa = 1/2$ and the
Hawking temperature is $T_{\mathrm{H}} = 1/(4\pi)$.

\begin{figure}[t]
\centering\includegraphics[width=\textwidth]{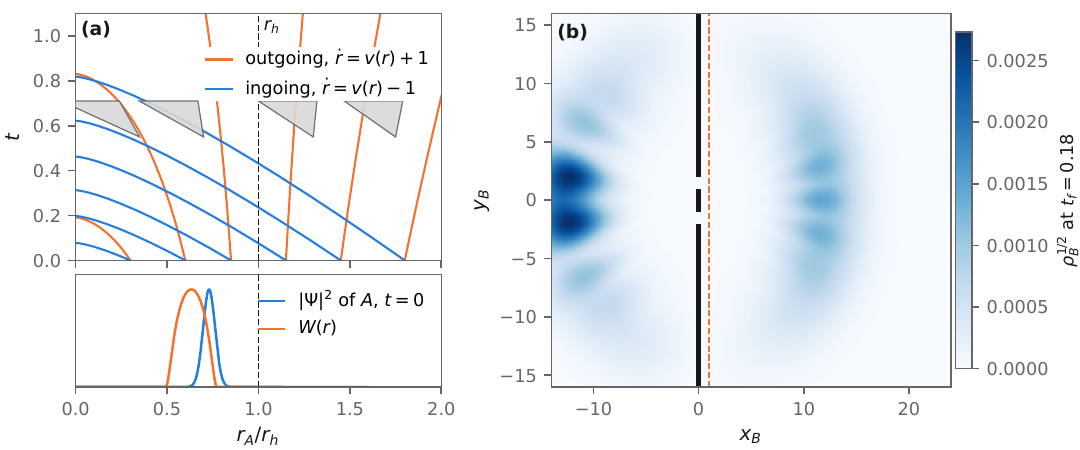}
\caption{\label{fig:setup}The two halves of the horizon model
(Supplementary Audio-Visualisation~2). (a) Above, radial null rays of
the metric~\eqref{eq:pg_metric}, outgoing ($\dot{r} = v(r) + 1$) and
ingoing ($\dot{r} = v(r) - 1$), with light cones (grey) at four radii;
inside $r_h = 1$ both edges of every cone point inward. Below, the radial
density of $A$ at $t = 0$ scaled to unit maximum, centred at $r_0 = 0.73$
with $\sigma_A = 0.035$, and the pulse profile $W(r)$ of
equation~\eqref{eq:bump}, whose maximum is one, supported on $0.483 < r
< 0.783$. (b) The exterior density $\rho_B(x_B, y_B)$ at the readout
time $t_f = 0.18$, its square root shown on a relative colour scale,
with lengths in the detector unit $L_B$. The barrier and its two slits
at $x_B = 0$ are black, and the dashed line $x_B = 1$ is the finite-time
readout threshold beyond which a particle counts as transmitted.}
\end{figure}

Schwarzschild coordinates become singular at $r = r_h$, obscuring
simultaneous guidance across the horizon. A regular horizon-penetrating
slicing is provided by ingoing Painlev\'e-Gullstrand coordinates
$(t, r)$, in which the radial line element takes the form
\begin{equation}
  \dd s^2 = -\dd t^2 + \bigl(\dd r - v(r)\,\dd t\bigr)^2,
  \qquad
  v(r) = -\sqrt{\frac{r_h}{r}} = -r^{-1/2}.
\label{eq:pg_metric}
\end{equation}
Constant-$t$ hypersurfaces are spatially flat ($\sqrt{-g} = 1$, unit
lapse), and $t$ measures the proper time of observers falling freely
from rest at infinity. At fixed exterior radius $t$ advances at the rate
of Schwarzschild time, from which it differs by an $r$-dependent offset.
These coordinates are regular at the classical metric horizon (a
property of the chart, which alone changes no causal propagation),
whereas taking the ingoing $t = \mathrm{const}$ slices as the preferred
simultaneity surfaces of the non-local guidance law
\cite{bohm_dirac1998} is a further
physical postulate, and the calculation tests that foliation-dependent
model. Solving the classical mass-shell
relation $g^{\mu\nu}p_\mu p_\nu = -m_A^2$ for $E = -p_t$ gives the
river Hamiltonian $H_{\mathrm{cl}}(r, p) = v(r)p + \sqrt{p^2 + m_A^2}$,
whose radial light-cone velocities are $v(r) \pm 1$. Inside the horizon
($r < 1$), the inward flow exceeds the speed of light ($v(r) < -1$),
tilting both light-cone branches inward ($v(r) \pm 1 < 0$) so that no
classical signal or causal wave disturbance can propagate toward larger
$r$ (figure~\ref{fig:setup}). Supplementary Audio-Visualisation~2 opens
by illustrating this horizon kinematics directly against a ray-traced
Schwarzschild black hole (critical impact parameter $b_c =
\frac{3\sqrt{3}}{2}r_h \approx 2.598\,r_h$). It pairs light flashes
outside and inside $r_h$ with glass tones whose pitch tracks the outward
light-ray speed $v(r) + 1$, rising in pitch outside the horizon and
plunging to the $32\text{ Hz}$ sub-bass inside $r < r_h$ as the outgoing
wavefront is swept inward toward $r = 0$.

The choice of first-quantised wave equation for the infalling particle
$A$ is tightly constrained by causality and equivariance. A
non-relativistic Schr\"odinger equation advected by $v(r)$ has unbounded
group velocity $p/m_A + v(r)$, allowing high-momentum wave components to
leak directly out across $r = 1$ without a true horizon. The
square-root Salpeter operator $\sqrt{p^2 + m_A^2}$ is spatially
non-local, confounding entanglement transport with single-particle
non-locality, whereas the scalar Klein-Gordon current lacks a
positive-definite time component with which to define an equivariant
probability density. All three requirements are met by a $1+1$-dimensional radial
Painlev\'e-Gullstrand Dirac model, the Dirac equation on the radial
metric~\eqref{eq:pg_metric} with the flat spatial measure $\dd r$. In the chiral representation ($\alpha = \sigma_z$,
$\beta = \sigma_x$), symmetrising the river advection term to preserve
Hermiticity in $L^2(\dd r)$ gives
\begin{equation}
  H_{A,g}(t)
  = -\ii\bigl[v(r_A)I + \sigma_z\bigr]\partial_{r_A}
    - \frac{\ii}{2}v'(r_A)
    + m_A\sigma_x
    + \Delta H_{\mathrm{in}}(r_A, t),
\label{eq:dirac_pg}
\end{equation}
whose hyperbolic characteristics move strictly along the geometric light
rays $\dot{r} = v(r) \pm 1$.

Far outside the black hole (where $|v(r_B)| \ll 1$; at $r_B = 10^4 r_h$,
for example, the static gravitational clock shift is $5 \times
10^{-5}$), the entangled partner $B$ moves in a flat two-dimensional
interferometer $(x_B, y_B) \in [-20, 28] \times [-24, 24]$ governed by
\begin{equation}
  H_B = s_B\left[-\frac{1}{2}\nabla_B^2 + V_B(x_B, y_B)
        - \ii\Gamma_B(x_B, y_B)\right],
\label{eq:hb}
\end{equation}
with laboratory time-scale factor $s_B = 14$ chosen so that $B$ crosses
the double-slit barrier while $A$ falls toward the central singularity.
The exterior lengths carry a detector unit of their own, $x_B =
x_{\mathrm{phys}}/L_B$, while time keeps the horizon unit, $t =
c\,t_{\mathrm{phys}}/r_h$, so that $s_B = \hbar r_h/(m_B c L_B^2)$ for a
detector particle of mass $m_B$. The exterior packet described below
has wavevector $k_0 = 8$ and moves at $v_{B,\mathrm{phys}}/c = s_B k_0
L_B/r_h = 112\,L_B/r_h$, which is non-relativistic for $L_B \ll 10^{-2}
r_h$.
The barrier $V_B$ has height $V_0 = 150$ over $x_B \in [-0.25, 0.25]$
(with edges smoothed over width $0.1$) and is pierced by two slits of
width $1.0$ centred at $y_B = \pm 1.5$. A quadratic absorbing potential
$\Gamma_B = 5(d/4)^2$ across a $4$-unit margin at each boundary removes
reflected packets before wrap-around. The joint two-component spinor
$\Psi_g(r_A, x_B, y_B, t) = (\Psi_{+,g}, \Psi_{-,g})^{\mathsf{T}}$
evolves under $H_g = H_{A,g}(t)\otimes 1 + 1\otimes H_B$ with no direct
interaction between $A$ and $B$.

Summing over $A$'s chiral index defines the positive Born density
$R_g = \Psi_g^\dagger\Psi_g = |\Psi_{+,g}|^2 + |\Psi_{-,g}|^2$, which
satisfies the continuity equation
\begin{equation}
  \partial_t R_g + \partial_{r_A} J_{A,g} + \nabla_B\cdot\bm{J}_{B,g}
  = -2 s_B \Gamma_B R_g,
\label{eq:continuity}
\end{equation}
with radial Dirac current and exterior Schr\"odinger current
\begin{equation}
  J_{A,g} = \Psi_g^\dagger\bigl[v(r_A)I + \sigma_z\bigr]\Psi_g,
  \qquad
  \bm{J}_{B,g} = s_B\,\mathrm{Im}\bigl(\Psi_g^\dagger\nabla_B\Psi_g\bigr).
\label{eq:currents}
\end{equation}
On the preferred Painlev\'e-Gullstrand foliation $t = \mathrm{const}$,
the deterministic guiding velocities are
\begin{equation}
  \dot{r}_A = \frac{J_{A,g}}{R_g}
  = v(r_A) + \frac{|\Psi_{+,g}|^2 - |\Psi_{-,g}|^2}{R_g},
  \qquad
  (\dot{x}_B, \dot{y}_B) = \frac{\bm{J}_{B,g}}{R_g},
\label{eq:pg_guidance}
\end{equation}
supplemented in the exterior absorbing margin by stochastic trajectory
termination with probability $1 - \exp(-2 s_B \Gamma_B \Delta t)$ per
time step $\Delta t$, the locally constant-rate form of the survival
factor $\exp[-\int 2 s_B \Gamma_B(\bm{Q}_B(s))\,\dd s]$ along the
exterior path $\bm{Q}_B(s)$. Because $|\Psi_{+,g}|^2 - |\Psi_{-,g}|^2
\le R_g$,
every interior trajectory satisfies $\dot{r}_A \le v(r_A) + 1 < 0$ for
$r_A < 1$ and falls inexorably inward, while any initial ensemble
matching $P(0) = R_g(0)$ maintains $P(t) = R_g(t)$ across the surviving
sample at all $t > 0$. With the absorber, $R_g$ is a subprobability
density. It gives the distribution of the surviving trajectories
relative to the original ensemble, and $R_g/\int R_g$ gives their
distribution conditioned on survival.

To mimic a horizon-straddling Hawking pair of mode frequency $\omega$ in
a controlled first-quantised setting, the initial state at $t = 0$ is
prepared as a Hawking-inspired entangled spatial wavepacket state,
\begin{equation}
  \Psi(r_A, x_B, y_B, 0)
  = \sum_{n=0}^{K-1} c_n\,a_n(r_A, 0)\,b_n(x_B, y_B, 0),
  \qquad
  c_n = \frac{\lambda^n}{\mathcal{N}_K},
\label{eq:schmidt}
\end{equation}
where $\lambda = \tanh r_s = \exp[-\omega/(2T_{\mathrm{H}})]$ sets the
entanglement squeezing and $\mathcal{N}_K^2 = \sum_{n=0}^{K-1}
\lambda^{2n}$. The index $n$ labels spatial Hermite modes of the two
packets (not the occupations $0$ and $1$ of a single fermionic Hawking
mode), and the weights $\lambda^n$ borrow their form from two-mode
squeezing. The mass $m_A = 60$ chosen below is independent of the
squeezing $\lambda = 0.5$, and neither is calibrated to a Hawking
spectrum. In the limit $K \to \infty$, and before the positive-energy projection and
L\"owdin orthonormalisation described below, Mehler's identity turns
equation~\eqref{eq:schmidt} into an Einstein-Podolsky-Rosen correlated
Gaussian linking $A$'s radial offset to $B$'s transverse coordinate
$y_B$. At the primary squeezing $\lambda = 0.5$ ($\omega/T_{\mathrm{H}}
= 1.39$), truncating at $K = 10$ discards a Schmidt weight
$\lambda^{2K} = 0.95 \times 10^{-6}$. The interior factors $a_n(r_A, 0)$
are constructed from displaced Hermite functions $h_n\bigl((r_A -
r_0)/\sigma_A\bigr)/\sqrt{\sigma_A}$ centred inside the horizon at
$r_0 = 0.73$ with width $\sigma_A = 0.035$ and fermion mass $m_A = 60$
(reduced Compton wavelength $0.017\,r_h$), multiplying the river-rest spinor
$(1, 1)^{\mathsf{T}}/\sqrt{2}$, projected onto the positive-energy free
Dirac subspace and L\"owdin-orthonormalised on the radial grid. The
exterior factors $b_n(x_B, y_B, 0) = g_x(x_B)\ee^{\ii k_0 x_B} h_n(y_B)$
combine a longitudinal Gaussian packet $g_x$ centred at $x_0 = -8$
(width $\sigma_x = 1.5$, wavevector $k_0 = 8$ directed toward the
barrier at $x_B = 0$) with the $n$th transverse Hermite mode of unit
width, illuminating the two slits with $n$-dependent symmetry. Because
$H_g$ contains no $A$-$B$ coupling, the $K$-term factorised expansion is
preserved at all later times, $\Psi_g(t) = \sum_{n=0}^{K-1}
c_n\,a_{n,g}(t)\, b_n(t)$, allowing each one-particle factor to be
propagated without three-dimensional grid truncation error. The interior
factors $a_{n,g}(t)$ stay orthonormal under the unitary interior
evolution. The absorber $\Gamma_B$ removes that property from the
exterior factors $b_n(t)$, so the expansion is no longer a Schmidt
decomposition with fixed coefficients.

The interior perturbation $\Delta H_{\mathrm{in}}(r_A, t) = g\,S(t)\,
W(r_A)\,I$ is a real, spin-independent potential multiplying the spinor
identity. In the chosen foliation it is an electrostatic-type coupling
to the time component, distinct from a Lorentz-scalar perturbation of
the mass, which would enter with $\beta = \sigma_x$. Its profile is the
smooth bump
\begin{equation}
  W(r) = \begin{cases}
    \exp\!\left(1 - \dfrac{1}{1 - z^2}\right), & |z| < 1, \\
    0, & |z| \ge 1,
  \end{cases}
  \qquad
  z = \frac{r - r_c}{3w},
\label{eq:bump}
\end{equation}
centred at $r_c = 0.633$ with scale $w = 0.05$, so that $W(r)$ is
infinitely differentiable and vanishes identically outside $(0.483,
0.783)$, more than $0.217\,r_h$ inside the horizon. The temporal profile
$S(t)$ equals unity on $[0.050, 0.110]$ with $C^1$ switching ramps of $\sin^2$ form and duration $0.015$ on $[0.035, 0.050]$ and $[0.110, 0.125]$, enclosing an
area $\mathcal{A} = \int S(t)\,\dd t = 0.075$. The coupling
strengths satisfy $|g| \le 100 < 2m_A = 120$. Pair creation lies outside
this fixed-particle-number model, and the free-flat negative-energy
weight $D_-(g)$ of section~\ref{sec:results} is a diagnostic of spinor
mixing, not a pair-production yield.

On each wave evolution, matched ensembles of $N = 10^6$ initial
configurations are followed to the readout time $t_f = 0.18$, when the transmitted conditional mean $\langle x_B \rangle_{x_B > 1}$ of
$B$ reaches $11.2$, against $12.2$ for free flight of the carrier, in
the downstream interference region. $A$'s packet then remains well
outside the inner grid regularisation region $r_A < 0.08$ (no path of
the $K = 10$ runs ends below $r_A = 0.1055$, and the radial weight below
$0.08$ remains far under $10^{-6}$). The equilibrium ensemble $E$ is
drawn from $R_{\mathrm{init}}(r_A, x_B, y_B) = |\Psi(r_A, x_B, y_B,
0)|^2$. Displaced non-equilibrium ensembles $N(\delta)$ take the same
initial coordinates and shift $r_A$ deeper inside the horizon by $d =
\delta\sigma_A$ ($\delta = 0.5$ and $1.0$), producing initial density
$P_d(r_A, x_B, y_B) = R_{\mathrm{init}}(r_A + d, x_B, y_B)$ with
$r_A(0) < 0.89$ for every particle. Integrating out $r_A$ leaves $B$'s
initial marginal distribution at $t = 0$ indistinguishable from Born
equilibrium; any subsequent anomaly at the exterior screen has been
transported across the horizon by configuration-space guidance.

\section{Chiral phase rotation, nonlinear response and endpoint
partition}
\label{sec:theory}

Why does equilibrium hide the interior pulse even after conditioning on
transmission through the exterior slits, and what physical mechanism
governs the non-equilibrium signal? Both questions admit analytical
answers.

In the decoupled factorised representation $\Psi_g(t) = \sum_n c_n
a_{n,g}(t) b_n(t)$, the exterior modes $b_n(t)$ are independent of $g$,
and unitarity of $H_{A,g}$ on the periodic radial grid preserves the
interior Gram matrix
$G^g_{mn}(t) = \langle a_{m,g}(t)|a_{n,g}(t)\rangle = \delta_{mn}$ for
all $t$. On the physical half-line the corresponding statement is
finite-time causality, since the earliest disturbance from the pulse
leaves its inner edge $r = 0.483$ at $t = 0.035$ along the faster inward
ray and reaches $r = 0$ at
$t_{\mathrm{front}}(0) = 0.035 + F(0.483) = 0.1834 > t_f$, where
$F(r) = r - 2\sqrt{r} + 2\ln(1 + \sqrt{r})$, so the pulse does not alter
the flux through the inner boundary before readout and
$G^g_{mn}(t) = G^0_{mn}(t)$ through $t_f$. The unnormalised surviving
exterior reduced operator, including boundary absorption,
$\hat{\rho}_{B,g}(t) = \sum_{mn} c_n c_m^* G^g_{mn}(t) |b_n(t)\rangle\langle b_m(t)|$,
is therefore $\hat{\rho}_{B,0}(t)$ on the half-line and
$\sum_n |c_n|^2 |b_n(t)\rangle\langle b_n(t)|$ on the periodic grid, in
both cases independent of $g$. In Born equilibrium,
the survival fraction, the slit-transmission yield, the transverse
screen distribution, and the conditional transmitted mean are all
strictly invariant under $\Delta H_{\mathrm{in}}$. For an unentangled
product state ($\lambda = 0, K = 1$), $a_{0,g}(r_A, t)$ cancels from
$\bm{J}_{B,g}/R_g$ pointwise, leaving every individual exterior
trajectory independent of $g$ even out of equilibrium.

When $P_d(q) \neq R_{\mathrm{init}}(q)$, define the conserved
initial density ratio $f_d(q) = P_d(q)/R_{\mathrm{init}}(q)$ and let
$\dd\nu(z) = R_{\mathrm{init}}(q)\,\dd q\,\dd U$ denote the equilibrium measure over initial coordinates and absorber
random numbers $U$ that all couplings and ensembles share (one uniform
per trajectory per time step).
Because $\langle A_g - A_0 \rangle_\nu = 0$ for any exterior endpoint
observable $A_g(z)$, its non-equilibrium response takes the covariance form
\begin{equation}
  \langle A_g - A_0 \rangle_{P_d}
  = \bigl\langle (f_d - 1)\bigl(A_g - A_0\bigr) \bigr\rangle_\nu.
\label{eq:neq_cov}
\end{equation}
Expanding $f_d - 1 = d\,\partial_{r_A}\ln R_{\mathrm{init}} +
\mathcal{O}(d^2)$ shows that linear non-equilibrium displacement $d$
couples directly to both pulse-odd ($\mathcal{O}(g)$) and pulse-even
($\mathcal{O}(g^2)$) trajectory deflections.

The microscopic origin of those deflections can be isolated by a
closed-form transformation along the two inward-moving chiral
characteristics of the Dirac operator~\eqref{eq:dirac_pg}. Introducing
the directional derivatives $D_\pm = \partial_t + \bigl[v(r_A) \pm
1\bigr]\partial_{r_A}$, the coupled spinor equations read
\begin{equation}
  \ii\bigl(D_\pm + \tfrac{1}{2}v'\bigr)\Psi_{\pm,g}
  = H_B\Psi_{\pm,g} + m_A\Psi_{\mp,g} + g S(t) W(r_A)\Psi_{\pm,g}.
\label{eq:chiral_raw}
\end{equation}
Let $\theta_\pm(r_A, t)$ solve the real scalar transport equations
$D_\pm\theta_\pm = S(t)W(r_A)$ with initial condition
$\theta_\pm(r_A, 0) = 0$, so that $\theta_\pm(r_A, t)$ integrates the
pulse profile backward along the faster ($v - 1$) and slower ($v + 1$)
infalling light rays terminating at $(r_A, t)$. Defining the chirally
rotated spinor $\Psi_{\pm,g} = \ee^{-\ii g\theta_\pm}\Phi_{\pm,g}$ and
the relative characteristic phase $\Delta\theta(r_A, t) = \theta_+ -
\theta_-$ removes the identity-coupled potential from the derivative side of
equation~\eqref{eq:chiral_raw}, yielding
\begin{equation}
  \ii\bigl(D_\pm + \tfrac{1}{2}v'\bigr)\Phi_{\pm,g}
  = H_B\Phi_{\pm,g} + m_A\ee^{\pm\ii g\Delta\theta}\Phi_{\mp,g}.
\label{eq:chiral_rot}
\end{equation}
Because $\theta_\pm$ is real and depends only on $(r_A, t)$, this local
chiral phase transformation leaves $R_g$, $\Psi_g^\dagger\sigma_z\Psi_g$,
and $\mathrm{Im}(\Psi_g^\dagger\nabla_B\Psi_g)$ pointwise invariant. The
transformed spinor $\Phi_g$ therefore generates the identical joint
velocity field~\eqref{eq:pg_guidance} as $\Psi_g$, with the entire
effect of the sub-horizon pulse absorbed into a rotated Dirac mass
operator,
\begin{equation}
  H_m(g) = m_A\bigl[\cos(g\Delta\theta)\,\sigma_x
           - \sin(g\Delta\theta)\,\sigma_y\bigr].
\label{eq:hm_rot}
\end{equation}

Equation~\eqref{eq:hm_rot} delivers three physical results at once.
First, in the massless limit $m_A = 0$, the coupling $g$ disappears
identically from equation~\eqref{eq:chiral_rot} and hence from the
guiding velocity field; a spin-independent sub-horizon potential cannot transmit a
signal through a massless $1+1$ Dirac particle even in the presence of
entanglement and quantum non-equilibrium. Second, a spatially uniform
potential ($W = \mathrm{const}$) yields $\theta_+ = \theta_-$ and
$\Delta\theta = 0$; the channel relies on differential phase
accumulation between the two inward light-cone speeds across a localised
interior gradient, mixed back together by the fermion mass $m_A$. Third,
expanding $H_m(g) = m_A\sigma_x + g H_1 + g^2 H_2 + \cdots$ with
$H_1 = -m_A\Delta\theta\,\sigma_y$ and $H_2 = -\frac{1}{2}m_A
(\Delta\theta)^2\sigma_x$ shows why a Hamiltonian linear in $g$
naturally drives both odd and even wave responses, and why finite-pulse
trigonometric turnover sets in once $|g\Delta\theta|$ ceases to be small
(since $0 \le S, W \le 1$, $|\Delta\theta| \le \mathcal{A} = 0.075$,
permitting phases up to $|g\Delta\theta| \le 7.5$ at $|g| = 100$).

Even if the wave expansion $\Phi_g = \phi_0 + g\phi_1 + g^2\phi_2 +
\cdots$ were truncated at first order, two further nonlinearities create
an $\mathcal{O}(g^2)$ rectified trajectory shift. Expanding the velocity
quotient $\bm{F}_g = (J_{A,g}, \bm{J}_{B,g})/R_g = \bm{F}_0 + g\bm{F}_1
+ g^2\bm{F}_2 + \cdots$ gives
\begin{equation}
  \bm{F}_1 = \frac{\bm{J}_1 - R_1\bm{F}_0}{R_0},
  \qquad
  \bm{F}_2 = \frac{\bm{J}_2 - R_1\bm{F}_1 - R_2\bm{F}_0}{R_0},
\label{eq:vel_quotient}
\end{equation}
while differentiating a guided path $Q_g(t) = Q_0(t) + g\xi(t) +
g^2\eta(t) + \cdots$ at fixed initial coordinates yields the variational
hierarchy evaluated along $Q_0(t)$,
\begin{equation}
  \dot{\xi} = \mathrm{D}\bm{F}_0\,\xi + \bm{F}_1,
  \qquad
  \dot{\eta} = \mathrm{D}\bm{F}_0\,\eta + \bm{F}_2
               + \mathrm{D}\bm{F}_1\,\xi
               + \frac{1}{2}\mathrm{D}^2\bm{F}_0[\xi, \xi],
\label{eq:traj_var}
\end{equation}
with $\xi(0) = \eta(0) = 0$. Reversing the sign of $g$ does not invert
the full initial-value problem because the inward river $v(r_A)$, the
squeezed state, and the displaced density $P_d$ retain fixed signs, so
no symmetry forces the even displacement $\eta$ to vanish.

At the exterior readout time $t_f$, let $I_g = \mathbf{1}\{\text{alive
and } X_g(t_f) > 1\}$ mark trajectories transmitted past the two-slit
barrier, with transmission yield $T_g = \langle I_g \rangle$ and
transmitted transverse mean $\mu_g = \langle I_g Y_g \rangle / T_g$.
Relative to the unperturbed baseline $g = 0$, the shift $M_g = \mu_g -
\mu_0$ splits into odd and even components,
\begin{align}
  M_{\mathrm{odd}}(g)
  &= \frac{M_{+g} - M_{-g}}{2} = b_1 g + b_3 g^3 + \cdots,
  \nonumber\\
  M_{\mathrm{even}}(g)
  &= \frac{M_{+g} + M_{-g}}{2} = a_2 g^2 + a_4 g^4 + \cdots.
\label{eq:modd_meven}
\end{align}
These formal series assume smooth dependence of $\langle I_g Y_g \rangle$
and $T_g > 0$ on $g$.
If the interior perturbation fluctuates randomly between $+g$ and $-g$
with equal probability (zero mean forcing, $\langle g \rangle = 0$), the
resulting exterior ensemble has yield-weighted transmitted shift
\begin{equation}
  M_{\mathrm{mix}}(g)
  = \frac{T_{+g}\mu_{+g} + T_{-g}\mu_{-g}}{T_{+g} + T_{-g}} - \mu_0
  = M_{\mathrm{even}}(g) + \frac{T_o}{T_e}M_{\mathrm{odd}}(g),
\label{eq:mmix}
\end{equation}
where $T_e = \frac{1}{2}(T_{+g} + T_{-g})$ and $T_o = \frac{1}{2}
(T_{+g} - T_{-g})$, while the centred numerator $N_g = T_g M_g$ has even
part $N_e = T_e M_{\mathrm{mix}}$. Over $N$ common initial draws, the
paired sampling variance of $M_{\mathrm{even}}$ follows from the
per-trajectory influence function $\phi_g(i) = I_{g,i}(Y_{g,i} -
\mu_g)/T_g$ via $\phi_{\mathrm{even}} = \frac{1}{2}(\phi_{+g} +
\phi_{-g}) - \phi_0$ and $\mathrm{SE}(M_{\mathrm{even}}) =
\sqrt{\mathrm{Var}(\phi_{\mathrm{even}})/N}$, cancelling common baseline
noise across the $10^6$ matched pairs.

Finally, pairing each trajectory's transmission status between $g$ and
$g = 0$ defines three disjoint indicator sets. The commonly transmitted
paths are $C_g = I_g I_0$, the newly transmitted paths $G_g = I_g(1 - I_0)$, and
the newly blocked paths $L_g = I_0(1 - I_g)$. These partition the centred
shift into an identity free of derivative approximations,
\begin{equation}
  T_g M_g = \bigl\langle C_g(Y_g - Y_0) \bigr\rangle
          + \bigl\langle G_g(Y_g - \mu_0) \bigr\rangle
          - \bigl\langle L_g(Y_0 - \mu_0) \bigr\rangle,
\label{eq:cgl_partition}
\end{equation}
separating lateral steering of commonly transmitted particles from
pulse-induced transmission-membership exchange at readout.

\section{Numerical validation and non-perturbative horizon transport}
\label{sec:results}

Propagating the $K$ single-particle factors of $\Psi_g(t)$ combines a
Chebyshev expansion of $\exp(-\ii H_{A,g}\Delta t)$ on $N_A = 1024$
periodic radial points ($r_A \in [0, 1.6)$, with $v(r_A) = -r_A^{-1/2}$
on $[0.08, 1.40]$ smoothly closed across the periodic boundary) and a
Strang split-operator fast Fourier transform for $H_B$ on an $N_B \times
N_B = 1024 \times 1024$ Cartesian grid, stepped at $\Delta t =
7.143 \times 10^{-5}$ ($2520$ wave steps to $t_f = 0.18$). Integrating
$10^6$ trajectories across interference fringes demands particular care
near density minima of $R_g$, where $\bm{J}_{B,g}/R_g$ develops rapid
vortex shear. Preliminary tests showed that a fixed-step second-order
Heun integrator drifts by $0.060\,L_B$ within half a
grid spacing of an analytic vortex and violates equilibrium
equivariance across $10^6$ paths ($z_B = 6.32$). Here $z_B =
(\chi^2 - \mathrm{dof})/\sqrt{2\,\mathrm{dof}}$ is the standardised
Pearson statistic of the equilibrium ensemble's exterior position
histogram against the Born marginal, its largest value over the saved
times. Replacing fixed steps
with an adaptive fifth-order Dormand-Prince $5(4)$ integrator per
trajectory (local tolerance $10^{-6}$ mesh spacings, cubic Hermite
temporal interpolation of the wave factors across each $\Delta t$,
four-point Lagrange spatial interpolation of the one-body factors rather
than the density and current, and no artificial density cutoff) reduces
that drift to at most $1.8 \times 10^{-5}\,L_B$ and restores equilibrium
equivariance. On the matched product benchmark $z_B$ falls from $6.32$
to $1.67$, and the primary $K = 10$ runs give $z_B = 2.26$. Zero trajectories hit the $20\,000$-substep limit in
any $K \ge 10$ run. On four processor cores, a $K = 10$ calculation
propagating three $10^6$-pair ensembles across $2520$ steps takes
roughly $3.3$ hours of wall-clock time, about $13$ core-hours per
coupling value and $279$ core-hours for the complete $23$-run set.

Before examining non-equilibrium signals, three physical null tests
verify that no numerical leak mimics a horizon channel. First, in the
Born equilibrium ensemble $E$ at $|g| = 100$, between $1.49 \times 10^5$
and $2.03 \times 10^5$ exterior trajectories switch spatial histogram
bins relative to $g = 0$,
yet the transmitted screen shifts cancel to $M_{+100} = +0.0006(10)$,
$M_{-100} = -0.0008(10)$, $M_{\mathrm{odd}}(100) = +0.0007(7)$, and
$M_{\mathrm{even}}(100) = -0.00009(65)$ (table~\ref{tab:primary}). Paired
Wald $\chi^2$ comparisons, using the centred covariance of the category
differences, across the
$64 \times 64$ exterior position bins and across the transmitted $y_B$
fringe histogram give $p = 0.352$ and $0.966$ at $g = +100$, and $p =
0.260$ and $0.784$ at $g = -100$, while the equilibrium shifts of
$+0.00029(33)$ and $-0.00037(46)$ at $|g| = 25$ and $50$ remain zero within error. Each comparison pairs a path's category at $g$
with its category at $g = 0$, the categories being the $64 \times 64$
position bins or the $256$ transmitted $y_B$ bins, with one more for
absorbed paths and, for the fringes, one for surviving untransmitted
paths; categories with fewer than $20$ transitions are pooled, and the
rank is taken after the conservation constraint. Second, in the
unentangled product state ($\lambda = 0,
K = 1$) at $g = +100$, no pair changes transmission status in $N(1.0)$,
the transmitted mean moves by $-7.1 \times 10^{-6}$, and all but two
substep-saturated trajectories out of $10^6$ match their $g = 0$ twins
within $10^{-6}$ grid units. Third, an independent three-oscillator test
reproduces the $\alpha = 0.1$ impulsive momentum-kick peak departure
$|\rho_A - \rho_A^{\mathrm{eq}}| = 0.0342$ at $t = \pi$, against the
peak of about $0.03$ in figure~5(d) of~\cite{kandhadai2020} ($0.0210$
after Gaussian smoothing of standard deviation $0.15$ in $x_A$) while its
$\alpha = 0$ control stays within three-sigma counting noise ($0.0035$
against $0.0055$).

\begin{table}[t]
\caption{\label{tab:primary}Exterior double-slit transmission yields
$T_g$ and transverse mean shifts $M_g = \mu_g - \mu_0$ at $t_f = 0.18$
across $N = 10^6$ matched pairs ($\lambda = 0.5, K = 10, |g| = 100$)
for Born equilibrium $E$ and displaced interior ensembles $N(0.5)$ and
$N(1.0)$. Parentheses denote one paired standard error in the last
digits. The last row gives the percentage of the $10^6$ pairs whose
transmission status at $g = +100$ or at $g = -100$ differs from that at
$g = 0$.}
\centering
\vspace{0.5em}
\begin{tabular}{@{}lrrr@{}}
\toprule
Quantity & Equilibrium $E$ & $N(0.5)$ & $N(1.0)$ \\
\midrule
$T_0$ & $0.299210$ & $0.299790$ & $0.296703$ \\
$T_{+100}$ & $0.299197$ & $0.299789$ & $0.296297$ \\
$T_{-100}$ & $0.299158$ & $0.299861$ & $0.297209$ \\
$M_{+100}$ & $+0.0006(10)$ & $+0.0927(9)$ & $+0.1814(10)$ \\
$M_{-100}$ & $-0.0008(10)$ & $-0.1388(10)$ & $-0.2765(12)$ \\
$M_{\mathrm{odd}}(100)$ & $+0.0007(7)$ & $+0.1157(7)$ & $+0.2290(9)$ \\
$M_{\mathrm{even}}(100)$ & $-0.00009(65)$ & $-0.02303(61)$ & $-0.04759(70)$ \\
$M_{\mathrm{mix}}(100)$ & $-0.00009(65)$ & $-0.02305(61)$ & $-0.04794(70)$ \\
Switched transmission (\%) & $0.198$ & $0.172$ & $0.228$ \\
\bottomrule
\end{tabular}
\end{table}

Once the infalling fermion departs from quantum equilibrium inside the
horizon, the exterior interference pattern shifts decisively
(table~\ref{tab:primary}, figure~\ref{fig:horizon}, and Acts~II and~III
of Supplementary Audio-Visualisation~2). In the primary displaced
ensemble $N(1.0)$, opposite interior pulses steer the transmitted
exterior mean asymmetrically by $M_{+100} = +0.1814(10)$ and $M_{-100} =
-0.2765(12)$. Their antisymmetric component reaches
$M_{\mathrm{odd}}(100) = +0.2290(9)$ ($256$ standard errors), while
their symmetric half-sum leaves a rectified, one-way shift
\begin{equation}
  M_{\mathrm{even}}(100) = -0.04759 \pm 0.00070,
\label{eq:meven_result}
\end{equation}
$68$ paired standard errors from zero. In Supplementary
Audio-Visualisation~2,
the sub-horizon pulse sounds as a muffled left-channel transient
following $S(t)$, while the exterior readout is mapped to a right-channel
A-major chord detuned by $600$ cents per unit of transmitted mean shift,
which makes this contrast directly audible. The detuning is driven across
the post-slit arrival window as the packet crosses the slits. In the Born
equilibrium of Act~I the voices for $g = +100$ and $g = -100$ glide to
$+0.385$ and $-0.493$ cents, an invariant unison within $0.5$ cents,
whereas out of equilibrium they glide to $+108.8$ cents in Act~II and
$-165.9$ cents in Act~III. Both voices then glide onto the even part,
$M_{\mathrm{even}}(100)$, at $-28.6$ cents. The product-state control
voice enters at $-0.0043$ cents, in unison with the no-pulse voice. Halving the initial interior
displacement to $N(0.5)$ halves both signals to $M_{\mathrm{odd}}(100) =
+0.1157(7)$ and $M_{\mathrm{even}}(100) = -0.02303(61)$, consistent with
the leading linear $d$-dependence of equation~\eqref{eq:neq_cov}. For an equal-probability source mixture of $+100$ and $-100$ pulses,
weighting the two runs by their actual transmission yields gives $M_{\mathrm{mix}}(100) = -0.04794(70)$, differing from
$M_{\mathrm{even}}(100)$ by only $-3.5 \times 10^{-4}$ ($0.74\%$).

\begin{figure}[t]
\centering\includegraphics[width=\textwidth]{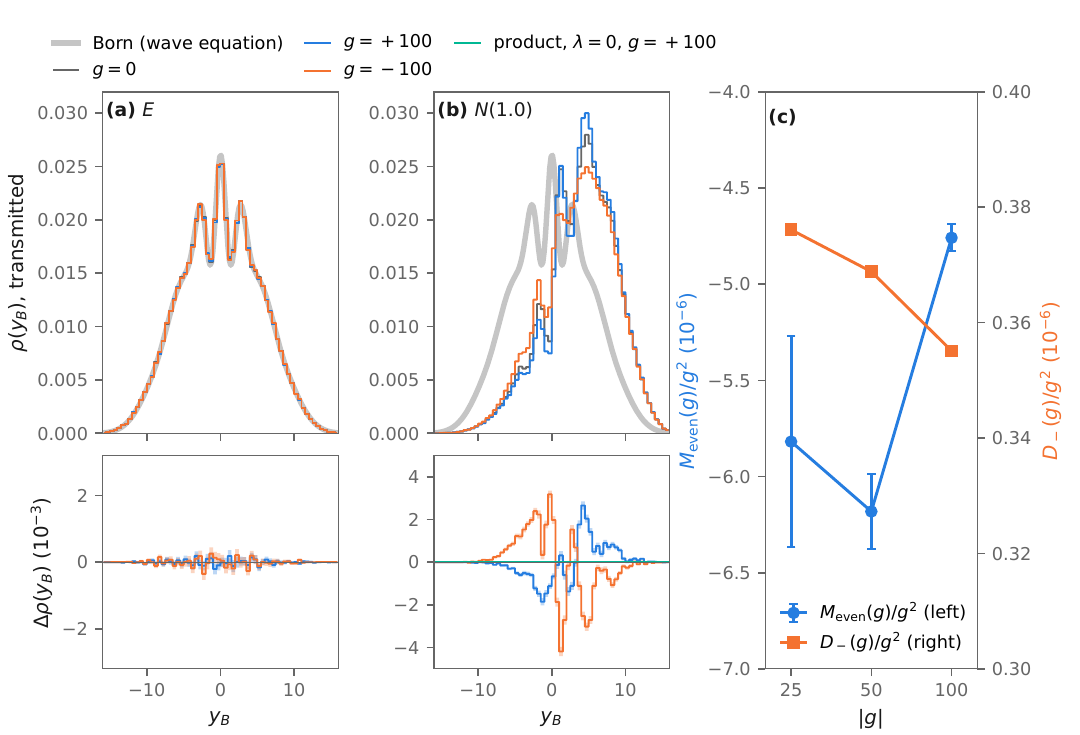}
\caption{\label{fig:horizon}The exterior screen at $t_f = 0.18$ across
$10^6$ matched pairs ($\lambda = 0.5$, $K = 10$). (a) Transmitted
arrivals ($x_B > 1$) of the equilibrium ensemble $E$ in $64$ bins of $y_B$
for $g = 0$, $+100$ and $-100$, on the Born pattern of the wave equation
(broad grey curve), each normalised per injected pair so that it
integrates to the transmission yield $T_g$; below, their differences
$\Delta\rho(y_B)$ from $g = 0$ with one paired standard error (shaded). Both histograms cover $|y_B| < 16$, and the $45$ to $142$ transmitted
arrivals outside that window are included in $T_g$. (b) The same for the
displaced ensemble $N(1.0)$ (whose unperturbed $g =
0$ fringes already depart from the grey Born curve through passive
non-equilibrium transfer across the entangled state), with the
difference for the unentangled product state ($\lambda = 0$, $g = +100$)
in green. (c) The quadratic susceptibility $M_{\mathrm{even}}(g)/g^2$ in $N(1.0)$,
with one paired standard error (left axis), and the negative-energy
weight $D_-(g)/g^2$ (right axis), both in units of $10^{-6}$. Here $D_-$
is the free-flat negative-energy spinor weight's maximum over all $2520$
wave steps, averaged over $+g$ and $-g$.}
\end{figure}

\begin{table}[t]
\caption{\label{tab:conv}Single-parameter discretisation and
Schmidt-truncation checks on $M_{\mathrm{even}}(100)$ across the same
$10^6$ initial configurations in $N(1.0)$ and $E$, relative to the base
resolution ($\Delta t = 7.143 \times 10^{-5}$, $N_B = 1024$, $N_A =
1024$, $K = 10$).}
\centering
\vspace{0.5em}
\begin{tabular}{@{}lrr@{}}
\toprule
Refinement & $\Delta M_{\mathrm{even}}(100)$ in $N(1.0)$ ($10^{-4}$)
           & $\Delta M_{\mathrm{even}}(100)$ in $E$ ($10^{-4}$) \\
\midrule
$\Delta t / 2$ ($5040$ steps) & $-1.16 \pm 1.06$ & $+2.04 \pm 1.20$ \\
$N_B = 1536$ exterior grid    & $-2.68 \pm 1.76$ & $+0.52 \pm 1.89$ \\
$N_A = 2048$ interior grid    & $-0.10 \pm 0.19$ & $-0.37 \pm 0.49$ \\
$K = 12$ Schmidt modes        & $-0.41 \pm 4.12$ & $-0.41 \pm 3.33$ \\
\bottomrule
\end{tabular}
\end{table}

Table~\ref{tab:conv} tests the numerical stability of
equation~\eqref{eq:meven_result} by refining each discretisation and
truncation parameter in turn on the same $10^6$ starting points: halving
the wave step $\Delta t$, increasing the exterior interferometer grid to
$1536^2$, doubling the interior Dirac grid to $2048$, and extending the
Schmidt sum to $K = 12$, which reduces the discarded initial weight to $0.06
\times 10^{-6}$. None shifts $M_{\mathrm{even}}(100)$ by more than
$2.7 \times 10^{-4}$ ($0.6\%$ of the signal, and at most $1.5$ paired
standard errors in $N(1.0)$, against $1.7$ in $E$ for the halved time
step). These one-at-a-time checks do not form a joint
extrapolation error bar, though the signal is stable under the reported
refinements.

\begin{table}[t]
\caption{\label{tab:scaling}Pulse-amplitude scaling and endpoint
partition~\eqref{eq:cgl_partition} of the exterior non-equilibrium
response in $N(1.0)$ across $10^6$ matched pairs, alongside the free-flat
negative-energy spinor weight $D_-$, its maximum over all $2520$ wave
steps averaged over $+g$ and $-g$ (the river gradient alone gives
$4.1 \times 10^{-6}$ at $g = 0$).}
\centering
\footnotesize
\vspace{0.5em}
\begin{tabular}{@{}lrrrrrr@{}}
\toprule
$|g|$ & $M_{\mathrm{odd}}$ & $M_{\mathrm{even}}$
      & $M_{\mathrm{even}}/g^2$
      & Common even & Exchange even & $D_-/g^2$ \\
      & & & ($10^{-6}$) & & & ($10^{-6}$) \\
\midrule
$25$  & $+0.06149(38)$ & $-0.00364(34)$ & $-5.82(55)$
      & $-0.00406(11)$ & $+0.00042(32)$ & $0.376$ \\
$50$  & $+0.12108(58)$ & $-0.01545(49)$ & $-6.18(20)$
      & $-0.01557(21)$ & $+0.00011(44)$ & $0.369$ \\
$100$ & $+0.22895(89)$ & $-0.04759(70)$ & $-4.76(7)$
      & $-0.04829(37)$ & $+0.00071(58)$ & $0.355$ \\
\bottomrule
\end{tabular}
\end{table}

Comparing $|g| = 25$, $50$, and $100$ against the shared $g = 0$
baseline reveals how the channel transitions from perturbative quadratic
rectification to finite-amplitude suppression
(table~\ref{tab:scaling}). Between the two weaker pulses, the quadratic
susceptibility $A_2(g) = M_{\mathrm{even}}(g)/g^2$ is statistically
stationary, with paired difference $A_2(25) - A_2(50) = (+0.36 \pm 0.43)
\times 10^{-6}$ ($0.8$ standard errors), while the linear odd slope
$B_1(g) = M_{\mathrm{odd}}(g)/g$ already exhibits slight negative
curvature, $B_1(25) - B_1(50) = (+3.8 \pm 1.0) \times 10^{-5}$. At
$|g| = 100$, however, quadratic extrapolation from $|g| = 50$ would
predict $4M_{\mathrm{even}}(50) = -0.0618$, whereas the measured shift
is $23.0\%$ smaller in magnitude, giving a paired susceptibility drop
$A_2(50) - A_2(100) = (-1.42 \pm 0.15) \times 10^{-6}$ ($9.2$ standard
errors; $B_1$ drops by $5.5\%$, or $19$ standard errors). The centred
numerator $N_e/g^2$ drops by a matching $22.9\%$ from $-1.845 \times 10^{-6}$ at
$|g| = 50$ to $-1.423 \times 10^{-6}$ at $|g| = 100$, ruling out
transmission-yield normalisation as the cause. Meanwhile, the
free-flat negative-energy spinor weight $\sum_n |c_n|^2\langle
a_{n,g}|P_-^{\mathrm{flat}}|a_{n,g}\rangle$, whose maximum over all $2520$ wave steps averaged over $+g$ and $-g$
defines $D_-(g)$, scales almost purely as $g^2$ up to
$D_- = 3.55 \times 10^{-3}$ at $|g| = 100$
($D_-/g^2 = 0.355 \times 10^{-6}$, $3.7\%$ below its value at $|g| = 50$
against $23.0\%$ for $M_{\mathrm{even}}/g^2$), demonstrating that the rectified trajectory response
is not simply proportional to global negative-branch admixture. These
three points establish finite-amplitude suppression of the leading
quadratic susceptibility as $|g\Delta\theta|$ grows past unity in
equation~\eqref{eq:hm_rot}, without determining an asymptotic large-$g$
plateau.

\begin{figure}[t]
\centering\includegraphics[width=\textwidth]{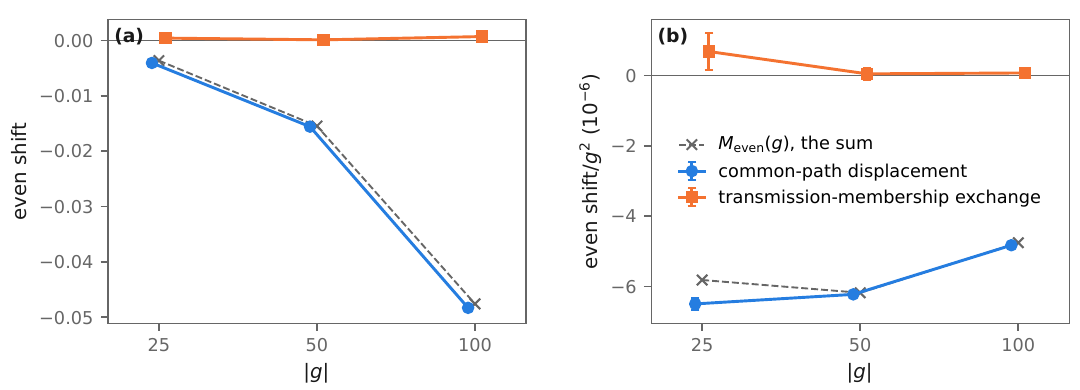}
\caption{\label{fig:partition}The rectified shift in $N(1.0)$ decomposed by the endpoint
partition~\eqref{eq:cgl_partition}. (a) The even parts of
the common-path displacement $\langle C_g(Y_g - Y_0)\rangle/T_g$ and of
the net transmission-membership exchange at readout $[\langle G_g(Y_g - \mu_0)\rangle -
\langle L_g(Y_0 - \mu_0)\rangle]/T_g$ at $|g| = 25$, $50$ and $100$, with
one standard error, and their sum $M_{\mathrm{even}}(g)$ (crosses), the
$+g$ and $-g$ terms each being normalised by their own $T_g$ before
averaging.
(b) The same divided by $g^2$.}
\end{figure}

Evaluating the paired endpoint decomposition~\eqref{eq:cgl_partition}
across the saved $10^6$-pair coordinates settles how the rectified shift
is delivered mechanically at the interferometer
(table~\ref{tab:scaling} and figure~\ref{fig:partition}). At $|g| =
100$, although $340$ pairs gain transmission and $746$ lose transmission
at $+100$ ($875$ gained and $369$ lost at $-100$), their even
contributions $+0.00295$ and $-0.00224$ cancel to $+0.00071(58)$,
consistent with zero within $1.2$ standard errors (and within $1.3$
standard errors at $|g| = 25$ and $50$). Virtually the entire rectified
signal, $-0.04829(37)$ out of $-0.04759(70)$, comes from common-path
lateral displacement of particles transmitted in both runs. Moreover,
the strong-pulse susceptibility drop sits at $24$ standard errors inside
that common-path displacement term, $(-1.40 \pm 0.06) \times 10^{-6}$,
against $(-0.03 \pm 0.14) \times 10^{-6}$ ($0.2$ standard errors) in
transmission-membership exchange. Separating the internal shares of wave-source turnover,
velocity-quotient nonlinearity~\eqref{eq:vel_quotient}, and trajectory
curvature~\eqref{eq:traj_var} within that common-path shift requires
time-resolved response histories beyond endpoint coordinates.

\section{Non-equilibrium generation inside black holes and physical
implications}
\label{sec:discussion}

Can a pilot wave carry a signal out of a black hole? Within the
horizon-penetrating first-quantised Dirac model analysed here, the answer is yes when four requirements hold together with a non-zero
causal and statistical overlap between $f_d - 1$ and $A_g - A_0$ in
equation~\eqref{eq:neq_cov}. The interior potential must vary in space
($W' \neq 0$), the pair must be entangled across the horizon
($\lambda > 0$), the interior ensemble must depart from Born equilibrium
($P \neq |\Psi|^2$), and a non-zero Dirac mass ($m_A > 0$) must mix the
chiral branches so that local interior potentials are not absorbed into
pure light-cone phase factors. Under
those conditions, non-local guidance along the preferred
Painlev\'e-Gullstrand foliation steers exterior interference fringes
without disturbing the exterior reduced density operator or any
equilibrium observable. Relativistic signal-locality across an event
horizon is therefore not an intrinsic geometric barrier of pilot-wave
kinematics, even when the interior wave equation has strictly
inward-pointing light cones; it is a statistical symmetry of the Born
measure, masking an underlying foliation-dependent causal structure.

In a fixed-background calculation, interior non-equilibrium had to be
supplied as an initial condition because equivariant continuity
conserves the ratio $f = P/R$ along every trajectory. Inside a physical
black hole, however, fixed-background semiclassical mechanics breaks
down, and extreme gravitational curvature offers natural mechanisms to
generate $P \neq |\Psi|^2$ dynamically from an initially equilibrium
universe. Even for a large black hole whose horizon curvature is mild,
so that a horizon-straddling Hawking pair $(A, B)$ forms near $r = r_h$
close to Born equilibrium, the infalling partner $A$ reaches the
region where the Kretschmann curvature $K = 12 r_h^2/r^6$ attains the
Planck value $\ell_{\mathrm{Pl}}^{-4}$, at $r_{\mathrm{QG}} \sim
12^{1/6}(r_h \ell_{\mathrm{Pl}}^2)^{1/3}$, within a
Painlev\'e-Gullstrand fall time $\Delta t \sim 2r_h/(3c)$, microseconds
for a solar-mass hole. Its entanglement with the outgoing quantum $B$
reaches that region provided the correlations survive the intervening
dynamics. At the Wheeler-DeWitt level \cite{valentini2021,valentini2023} the
formal density $R = |\Psi|^2$ obeys the same continuity equation as $P$,
so that $(\partial_t + \bm{v}\cdot\nabla)(P/R) = 0$, but its
non-normalisability prevents a global Born equilibrium probability
measure from existing at Planckian curvature. In a semiclassical
expansion at order $m_{\mathrm{Pl}}^{-2}$
\cite{kiefer1991,valentini2023}, by contrast, spatially varying
non-Hermitian terms in the wave equation of the matter wave function
$\psi$ actively source
$(\partial_t + \bm{v}\cdot\nabla)(P/|\psi|^2) \neq 0$. Kiefer and
Wichmann's restoration of unitarity through back-reaction in a
Born-Oppenheimer scheme \cite{kiefer2018}, retaining the standard
Schr\"odinger inner product, relies on a perturbative WKB regime that
fails as $r \to r_{\mathrm{QG}}$. Inside $r \lesssim r_{\mathrm{QG}}$, collapsing matter and
high-curvature fluctuations scatter the infalling partner directly
within the non-equilibrium core, while any correlations imprinted during
earlier infall become active once $P$ departs from $|\psi|^2$.

A second, short-distance mechanism regularises the guiding current at a
fundamental length scale: whereas static spatial smearing preserves a
modified equilibrium measure, time-dependent smearing in rapidly varying
regimes can drive an equilibrium ensemble out of equilibrium
\cite{valentini2024}, an effect recently proposed for test in
high-energy collider experiments \cite{valentini2025}. Valentini
motivated that smearing by the unbounded velocities of non-relativistic
trajectories near nodes \cite{valentini2024}, whereas the flat-spacetime
Dirac velocity obeys $|\bm{J}/R| \le c$, so hypothesising a
time-dependent ultraviolet smearing near $\ell_{\mathrm{Pl}}$ across the
horizon's trans-Planckian mode-stretching zone is an independent
near-horizon mechanism for breaking equivariance.

Combining dynamical non-equilibrium generation with the rectified even
component $M_{\mathrm{even}}$ changes the character of horizon
signalling altogether. In a linear channel, thermal or turbulent
scattering inside $r < r_h$ fluctuates in sign with zero mean
($\langle g \rangle = 0$) and cancels odd responses because
$M_{\mathrm{odd}}(-g) = -M_{\mathrm{odd}}(g)$. Here, an
equal-probability mixture of opposite-sign pulses leaves the net shift
$M_{\mathrm{mix}}(100) = -0.04794(70)$. Random zero-mean collisions
inside the horizon do not cancel out. Because quadratic rectification
steers exterior trajectories in one direction regardless of pulse sign,
interior scattering drives a net exterior drift so long as entanglement
and non-equilibrium persist across the interaction region. Rather than
an artificial signalling protocol, continuous subquantum leakage across
the horizon becomes the expected physical norm whenever extreme
curvature or near-horizon ultraviolet physics breaks Born equivariance.

That continuous leakage undercuts the shared Born-equilibrium premise
of both Hawking's information-loss argument \cite{hawking1976} and the
firewall trilemma \cite{almheiri2013}. Standard quantum theory assumes that the reduced density
operator $\hat{\rho}_{\mathrm{out}}$ exhausts the statistics of
outgoing radiation, so unitary pure-state evaporation, low-energy
effective field theory outside $r_h$, and a locally smooth horizon
cannot coexist at late times without violating entanglement monogamy
\cite{almheiri2013}. Once Born equilibrium fails, strong subadditivity
still holds for the wave state $\Psi$ and keeps
$\hat{\rho}_{\mathrm{out}}$ mixed across a smooth horizon, yet
$\hat{\rho}_{\mathrm{out}}$ no longer exhausts the accessible
statistics of outgoing radiation. A thermal or interior-independent
$\hat{\rho}_{\mathrm{out}}$ therefore does not imply information loss.
Linear wave evolution, wave-function entanglement monogamy, and a
locally smooth classical horizon hold together while interior matter
perturbations imprint state-dependent departures
$P_{\mathrm{out}} \neq \rho_{\mathrm{Born}}$ directly onto outgoing
trajectories \cite{valentini2004,kandhadai2020}.

If horizon leakage is the physical norm, three physical suppression
mechanisms explain why stellar and supermassive black holes exhibit no
obvious anomaly. As the product control ($\lambda = 0$) confirms,
classical accreting plasma and ambient radiation unentangled with
interior degrees of freedom carry zero horizon signal, while for a
$10\,M_\odot$ hole the genuinely entangled Hawking flux at
$T_{\mathrm{H}} \sim 6\text{ nK}$ is completely swamped by the cosmic
microwave background. The massless null ($m_A = 0$) of
section~\ref{sec:theory} shows, moreover, that for the radial
identity-coupled channel studied here, radially moving massless quanta
remain silent; while $3+1$-dimensional angular momentum and
spin-connection coupling could open a subleading massless channel (whose
$1/r_h$ angular energy scale tracks $k_{\mathrm{B}} T_{\mathrm{H}}$),
the massive rest-mass channel is exponentially suppressed for
$k_{\mathrm{B}}T_{\mathrm{H}} \ll m c^2$. Dense surrounding matter can
also relax coarse-grained exterior distributions back toward $|\Psi|^2$
\cite{valentini2004,towler2012}. All three filters lift for hot,
late-stage evaporating primordial black holes
($M \lesssim 10^{15}\text{ g}$,
$k_{\mathrm{B}}T_{\mathrm{H}} \gtrsim 10\text{ MeV}$) streaming
directly into vacuum above the electron rest-mass threshold, pointing to
Born-rule and polarisation anomalies in bursts from primordial black
holes as a concrete observational target \cite{valentini2007}.

Extending this fixed-background Dirac model to a pilot-wave quantum
field theory on curved spacetime will allow dynamical pair creation from
vacuum, gravitational back-reaction, transverse $3+1$-dimensional
angular modes for massless fields, and alternative horizon-penetrating
foliations to be tested on the same footing. Such a treatment will also
quantify how much subquantum information survives coarse-grained
relaxation over an evaporation history. Within the relativistic horizon
dynamics calculated here, inward-tilted light cones block outward
signals only through an equilibrium statistical cancellation; once
interior physics departs from $|\Psi|^2$, entangled trajectories carry a
rectified imprint directly across a smooth event horizon.

\section*{Supplementary audio-visualisations}

Two stereo audio-visualisations accompany this article as supplementary
multimedia files. Both audio-visualisations are intended to be played with
sound enabled. The drone's swell and the glass tones of
Audio-Visualisation~2 follow the infall and the light rays of the geometry,
while the voices of Audio-Visualisation~1 and the chord of
Audio-Visualisation~2 are driven by the stored million-pair results.
\begin{itemize}
\item \textbf{Supplementary Audio-Visualisation~1} (\emph{The hidden
signal: two entangled particles in and out of quantum equilibrium},
2~min~19~s) shows the two-box flat-spacetime experiment of
section~\ref{sec:flat} across $10^6$ matched trajectory pairs. Box~$A$
is sonified in the left stereo channel (from C3 over a quiet ground
tone) and box~$B$ in the right channel (from E4, using twin voices
detuned by $20\text{ Hz}$ per unit of mean shift with and without the
potential barrier). In Scene~1 (Born equilibrium), $B$'s twin voices
remain fused in steady unison ($0.008\text{ Hz}$) after the barrier
strike at $t_0 = 1.5$; in Scene~2 ($x_A(0) < \pi/2$ non-equilibrium),
a beat grows in the right channel from $0\text{ Hz}$ at the barrier
strike to $6.2\text{ Hz}$ at $t = 3.65$.
\item \textbf{Supplementary Audio-Visualisation~2} (\emph{Can a pilot
wave carry a signal out of a black hole?}, 3~min~46~s) shows the
ray-traced Schwarzschild horizon with its Painlev\'e-Gullstrand radial
light cones and the infalling Dirac wavepacket beside the exterior
double-slit interferometer of sections~\ref{sec:model}
to~\ref{sec:results}. A $55$ and $110\text{ Hz}$ drone swells beneath
it on the $11.8\text{ s}$ infall period. Light flashes outside and
inside the horizon are mapped to rising and plunging glass tones
tracking $v(r) + 1$, and the sub-horizon pulse sounds as a muffled
transient in the left channel. A right-channel A-major chord is detuned
by $600$ cents per unit mean shift, driven across the post-slit arrival
window as the packet crosses the slits. Its voices for $+g$ and $-g$
glide to $+0.385$ and $-0.493$ cents in the equilibrium Act~I, within
$0.5$ cents of unison, whereas out of equilibrium they glide to $+108.8$
and $-165.9$ cents in Acts~II and~III. Both then glide onto the even part,
$M_{\mathrm{even}}(100)$, at $-28.6$ cents, while the unentangled
product control enters at $-0.0043$ cents.
\end{itemize}

\ack
Claude Opus 5.5 (Anthropic) was used under the author's direction to assist with auxiliary scripting, manuscript preparation, and technical checking; the author verified all derivations, computations, references, and text.

\appendix

\section{The quartic coefficient and its Born cancellation}
\label{app:c4}

Write $x = x_A$, $y = x_B$ and $V = V_A(x)$ for $t > t_0$, in the units
of section~\ref{sec:flat}, and let $a = |\Psi(t_0)|$ be the amplitude of
the common state at the switch, where $\Psi = a\,\ee^{\ii S}$. The
paired trajectories obey
\begin{equation}
  \ddot{x} = -V' - \mathcal{Q}_x,
  \qquad
  \ddot{y} = -\mathcal{Q}_y,
  \qquad
  \mathcal{Q} = -\frac{a_{xx} + a_{yy}}{2a},
\label{eq:app_newton}
\end{equation}
with the barrier term absent from the unperturbed pair. Because the two
waves coincide at the switch, $\delta a$ vanishes there together with
its first time derivative while $\delta S_t = -V$, and the continuity
equation then gives $\delta a_{tt} = V' a_x + \frac{1}{2}V'' a$, and
hence
\begin{equation}
  \delta\mathcal{Q}_{tt}
  = V'\mathcal{Q}_x - V''\frac{a_{xx}}{a} - V'''\frac{a_x}{a}
    - \frac{1}{4}V''''.
\label{eq:app_qtt}
\end{equation}
Differentiating the acceleration of $y$ twice along the two paths, with
$\delta\ddot{x} = -V'$, gives the right derivative $\delta y^{(4)} =
-\partial_y\delta\mathcal{Q}_{tt} + V'\mathcal{Q}_{xy}$, in which the
terms in $V'\mathcal{Q}_{xy}$ cancel; since $V''''$ carries no
dependence on $y$, division by $4! = 24$ leaves $\delta y = C_4\tau^4 + \mathcal{O}(\tau^5)$
with
\begin{equation}
  C_4(x, y) = \frac{1}{24}\left[V''\,\partial_y\!\left(\frac{a_{xx}}{a}\right)
            + V'''\,\partial_y\!\left(\frac{a_x}{a}\right)\right],
\label{eq:c4}
\end{equation}
every field taken at the switching configuration. For a factorised
amplitude $a = f(x)h(y)$ both quotients are independent of $y$ and $C_4$
vanishes.

An ensemble with density $P_s(x, y)$ at $t_0$ responds through its
average over the displaced paths, so that for a smooth test function $F$
the change $\delta\langle F(y)\rangle = \tau^4\int P_s C_4 F'(y)\,\dd x\,\dd y +
\mathcal{O}(\tau^5)$, and an integration by parts gives the change in
$B$'s marginal density,
\begin{equation}
  \delta p_B(y, \tau)
  = -\tau^4\,\partial_y\int P_s(x, y)\,C_4(x, y)\,\dd x
    + \mathcal{O}(\tau^5).
\label{eq:app_marginal}
\end{equation}
For the selected ensemble of section~\ref{sec:flat} the selection acts
at $t = 0$, and because the ratio $P/|\Psi|^2$ is carried unchanged
along the unperturbed flow, $P_s \propto \chi\,a^2$, where $\chi(x, y)$
is one on the configurations whose trajectories began with $x_A(0) <
\pi/2$ and zero elsewhere (a selection on $x_A(t_0)$ would define a
different ensemble).

The Born cancellation follows from the identity
\begin{equation}
  24\,a^2 C_4 = \partial_x\bigl[V''\,(a\,a_{xy} - a_x a_y)\bigr],
\label{eq:app_div}
\end{equation}
which expanding the derivative confirms term by term. On a Dirichlet
wall $\Psi$ vanishes at all times, so the wave equation there also sets
$\Psi_{xx} = 0$; near the wall at $x = 0$ the amplitude is therefore $a
= x f(y) + \mathcal{O}(x^3)$, which makes the bracket in
equation~\eqref{eq:app_div} $\mathcal{O}(x^3)$, as it is at $x = \pi$.
In Born equilibrium ($P_s = a^2$) the integral in
equation~\eqref{eq:app_marginal} reduces to these vanishing wall terms
and the quartic response of $B$'s marginal cancels at every $y$, which
is the invariance of $\hat{\rho}_B$ seen at fourth order along the
paths. A mask $\chi$ that cuts configuration space leaves edge terms
behind, and the selected ensemble responds at fourth order; these
statements are local and hold away from the nodes of $\Psi$.

\section*{References}
\bibliographystyle{iopart-num}
\bibliography{refs}

\providecommand{\hyph}{-}
\providecommand{\newblock}{}
\begin{thebibliography}{10}
\expandafter\ifx\csname url\endcsname\relax
  \def\url#1{{\tt #1}}\fi
\expandafter\ifx\csname urlprefix\endcsname\relax\def\urlprefix{URL }\fi
\providecommand{\eprint}[2][]{\url{#2}}

\bibitem{debroglie1928}
de~Broglie L 1928 La nouvelle dynamique des quanta {\em Electrons et Photons:
  Rapports et Discussions du Cinqui\`eme Conseil de Physique\/} (Paris:
  Gauthier-Villars) pp 105\hyph 32; {English} translation in Bacciagaluppi G
  and Valentini A 2009 \emph{Quantum Theory at the Crossroads} (Cambridge:
  Cambridge University Press)

\bibitem{bohm1952}
Bohm D 1952 {\em Phys. Rev.\/} {\bf 85} 166\hyph 93

\bibitem{holland1993}
Holland P~R 1993 {\em The Quantum Theory of Motion\/} (Cambridge: Cambridge
  University Press)

\bibitem{valentini1991a}
Valentini A 1991 {\em Phys. Lett. A\/} {\bf 156} 5\hyph 11

\bibitem{valentini1991b}
Valentini A 1991 {\em Phys. Lett. A\/} {\bf 158} 1\hyph 8

\bibitem{valentini2005}
Valentini A and Westman H 2005 {\em Proc. R. Soc. A\/} {\bf 461} 253\hyph 72

\bibitem{towler2012}
Towler M~D, Russell N~J and Valentini A 2012 {\em Proc. R. Soc. A\/} {\bf 468}
  990\hyph 1013

\bibitem{abraham2014}
Abraham E, Colin S and Valentini A 2014 {\em J. Phys. A: Math. Theor.\/} {\bf
  47} 395306

\bibitem{valentini2002a}
Valentini A 2002 {\em Phys. Lett. A\/} {\bf 297} 273\hyph 8

\bibitem{valentini2004}
Valentini A 2004 Black holes, information loss, and hidden variables
  arXiv:hep-th/0407032

\bibitem{valentini2007}
Valentini A 2007 {\em J. Phys. A: Math. Theor.\/} {\bf 40} 3285\hyph 303

\bibitem{kandhadai2020}
Kandhadai A and Valentini A 2020 {\em Int. J. Mod. Phys. A\/} {\bf 35} 2050031

\bibitem{valentini2021}
Valentini A 2021 Quantum gravity and quantum probability arXiv:2104.07966

\bibitem{valentini2023}
Valentini A 2023 {\em Found. Phys.\/} {\bf 53} 6

\bibitem{bohm_dirac1998}
D\"urr D, Goldstein S, M\"unch-Berndl K and Zangh\`i N 1999 {\em Phys. Rev.
  A\/} {\bf 60} 2729\hyph 36

\bibitem{kiefer1991}
Kiefer C and Singh T~P 1991 {\em Phys. Rev. D\/} {\bf 44} 1067\hyph 76

\bibitem{kiefer2018}
Kiefer C and Wichmann D 2018 {\em Gen. Relativ. Gravit.\/} {\bf 50} 66
  arXiv:1802.01422

\bibitem{valentini2024}
Valentini A 2024 {\em Ann. Fond. Louis de Broglie\/} {\bf 48} 329
  arXiv:2411.10782

\bibitem{valentini2025}
Valentini A and Varma M 2025 {\em Phys. Rev. D\/} {\bf 112} 112024

\bibitem{hawking1976}
Hawking S~W 1976 {\em Phys. Rev. D\/} {\bf 14} 2460\hyph 73

\bibitem{almheiri2013}
Almheiri A, Marolf D, Polchinski J and Sully J 2013 {\em J. High Energy
  Phys.\/}  JHEP02(2013)062

\end{thebibliography}

\end{document}